\documentclass[11pt]{article}

\usepackage[preprint]{acl}

\usepackage{times}
\usepackage{latexsym}

\usepackage[T1]{fontenc}

\usepackage[utf8]{inputenc}

\usepackage{microtype}

\usepackage{inconsolata}

\usepackage{graphicx}

\usepackage{booktabs}
\usepackage{tabularx}
\usepackage{array}
\usepackage{amsmath}
\usepackage{placeins}
\usepackage{subcaption}

\usepackage{xcolor}
\usepackage{listings}
\usepackage[most]{tcolorbox}
\tcbuselibrary{listings,breakable,skins}

\definecolor{PromptLight}{HTML}{E3F2FD}
\definecolor{PromptMid}{HTML}{2196F3}
\definecolor{PromptDark}{HTML}{0D47A1}
\definecolor{PromptPink}{HTML}{CF4173}
\definecolor{PromptInk}{HTML}{263238}

\lstdefinestyle{promptcode}{
    basicstyle=
        \color{PromptInk}
        \ttfamily
        \fontsize{7.2}{8.7}\selectfont,
    breaklines=true,
    breakatwhitespace=true,
    breakindent=0pt,
    columns=fullflexible,
    keepspaces=true,
    showstringspaces=false,
    aboveskip=0pt,
    belowskip=0pt,
    escapeinside={(*@}{@*)}
}

\tcbset{
    promptcommon/.style={
        enhanced,
        breakable,
        listing only,
        listing engine=listings,
        listing options={style=promptcode},
        boxrule=0.55pt,
        arc=1.5mm,
        left=2mm,
        right=2mm,
        top=2mm,
        bottom=2mm,
        before skip=7pt,
        after skip=8pt,
        fonttitle=\bfseries\footnotesize,
        attach boxed title to top left={
            xshift=2mm,
            yshift*=-1mm
        },
        boxed title style={
            boxrule=0pt,
            arc=1mm,
            left=2mm,
            right=2mm
        }
    }
}

\newtcblisting{systemprompt}[1]{
    promptcommon,
    title={#1},
    coltitle=white,
    colbacktitle=PromptDark,
    colframe=PromptMid!65,
    colback=PromptLight!42,
    boxed title style={
        colback=PromptDark,
        colframe=PromptDark,
        boxrule=0pt,
        arc=1mm,
        left=2mm,
        right=2mm
    }
}

\newtcblisting{userprompt}[1]{
    promptcommon,
    title={#1},
    coltitle=white,
    colbacktitle=PromptMid,
    colframe=PromptMid!55,
    colback=white,
    boxed title style={
        colback=PromptMid,
        colframe=PromptMid,
        boxrule=0pt,
        arc=1mm,
        left=2mm,
        right=2mm
    }
}

\newtcblisting{retryprompt}[1]{
    promptcommon,
    title={#1},
    coltitle=white,
    colbacktitle=PromptPink,
    colframe=PromptPink!65,
    colback=PromptPink!4,
    boxed title style={
        colback=PromptPink,
        colframe=PromptPink,
        boxrule=0pt,
        arc=1mm,
        left=2mm,
        right=2mm
    }
}

\newtcblisting{schemabox}[1]{
    promptcommon,
    title={#1},
    coltitle=PromptDark,
    colbacktitle=PromptLight,
    colframe=PromptDark!35,
    colback=black!1,
    boxed title style={
        colback=PromptLight,
        colframe=PromptDark!20,
        boxrule=0.4pt,
        arc=1mm,
        left=2mm,
        right=2mm
    }
}

\title{RAG Components Are Not Independently Rankable}

\author{
  Vishnu Prasad Vijaya Kumar\textsuperscript{1,2} \quad
  Iaroslav Neverov\textsuperscript{1} \quad
  Pavel Chizhov\textsuperscript{1,2} \\
  \textbf{Anton Changalidis}\textsuperscript{1} \quad
  \textbf{Vaiva Kazanaviciute}\textsuperscript{1} \quad
  \textbf{Pierre-Carl Langlais}\textsuperscript{1} \\
  \textbf{Anastasia Stasenko}\textsuperscript{1} \quad
  \textbf{Ivan P. Yamshchikov}\textsuperscript{1,2} \\[0.5em]
  \textsuperscript{1}PleIAs \\
  \textsuperscript{2}CAIRO, Technical University of Applied Sciences
  Würzburg-Schweinfurt \\[0.3em]
  \textbf{Correspondence:} \href{mailto:vishnu@pleias.fr}{vishnu@pleias.fr}
}

\begin{document}
\maketitle
\begin{abstract}
RAG systems are usually compared as complete pipelines, making it difficult
to attribute improvements to individual components. We evaluate chunking,
retrieval, fusion, and reranking through a full factorial design with paired
component substitutions and equal context budgets. Across five benchmarks,
the effect of a chunker depends on the retriever that consumes its output,
BM25 fusion changes direction by domain, and reranking is the only intervention we test that remains beneficial across upstream configurations. Claim-level transitions further show that similar net recall can conceal very different changes in visible evidence. These findings show that, for evidence delivery, RAG components cannot be ranked independently, and motivate
interaction-aware evaluation instead of winner-take-all pipeline comparisons.
\end{abstract}

\section{Introduction}
Retrieval-augmented generation is built from interchangeable parts. A collection is chunked, chunks are retrieved, candidates are optionally reordered by a reranker, and some prefix of the result reaches the generator's context window. Practitioners choose among these parts using end-to-end benchmark scores.

Such comparisons cannot identify what a component does. A leaderboard reports which complete configuration won, not why---the failure to identify the sources of empirical gains that \citet{lipton2019research} describe. When semantic chunking beats fixed-size chunking, the chunker may be better, or may merely suit the retriever it was paired with, or the dataset may favour the resulting evidence geometry: different claims with different consequences that no full-pipeline comparison can separate.

The comparison is also unfair. Passages are not a fixed unit of context, so five 512-token chunks expose twice the text of five 256-token chunks, and a system can score higher simply by supplying more material.

We stop before generation. Answer accuracy is a noisy proxy for evidence delivery: a generator can succeed from parametric knowledge despite poor retrieval, or fail despite sufficient evidence. Adding generators would also add another factor whose own behaviour---such as sensitivity to where evidence appears in the context---would mix with the component effects we want to isolate. Evidence delivery is the stage that chunking, retrieval, and reranking directly control, and a claim that never reaches the context cannot be grounded in it.

Instead we run the complete 4$\times$13$\times$4 factorial grid at five equal token capacities. Because every combination exists, a component effect is a paired difference: hold the question, dataset, capacity, and every other component fixed, change one component, and average.

Three findings follow, and they do not agree.

Chunking and retrieval are complementary rather than separately rankable. On FinanceBench, semantic chunking relative to Fixed-512 costs 2.6 points under dense retrieval and gains 2.7 under late interaction---an interaction of +5.24 points [2.37, 8.23]. A global chunker ranking averages this away.

Lexical fusion is not a safe default. Adding BM25 to a matched neural parent helps on MultiHop-RAG, QMSum and TAT-QA and harms on FinanceBench and LegalBench-RAG. The pooled effect is +0.91 points with an interval spanning zero, describing none of the five domains.

Reranking is the exception. It stays positive after upstream choices vary:
in all 240 dataset~$\times$~chunker~$\times$~retrieval-family~$\times$~reranker
cells, and in 776 of 780 cells at the level of individual retrievers.

Our contributions are:
\begin{itemize}
    \item \textbf{A paired-substitution framework.} Token-normalized comparison, claim-level recall, and paired analysis each exist in prior work; we combine them in one complete $4\times13\times4$ grid, which yields exact counterfactual pairs for component and interaction effects.
    \item \textbf{Component effects are conditional upstream but stable downstream}. The better chunker depends on the retriever, and the effect of BM25 fusion depends on the dataset; both reverse sign. Reranking is positive in all 240 dataset~$\times$~chunker~$\times$~retrieval-family~$\times$~reranker cells.
    \item \textbf{Claim transitions distinguish interventions with equal net effects}. Separating claims gained from claims lost shows whether a substitution exchanges visible evidence or adds it.
\end{itemize}

\section{Related work}

\textbf{Claim-level RAG evaluation}. Automated RAG evaluation frameworks assess dimensions such as context relevance, answer faithfulness, and answer relevance, including RAGAs and ARES \cite{es-etal-2024-ragas,saad-falcon-etal-2024-ares}. Fine-grained factual evaluation has also decomposed generated text into independently verifiable units: FActScore introduced atomic-fact evaluation, while RefChecker represented claims as claim triplets \cite{min-etal-2023-factscore, hu-etal-2024-knowledge}. Most directly, RAGChecker defines retriever claim recall as the proportion of reference-answer claims entailed by retrieved chunks, alongside several generator diagnostics \cite{ru2024ragchecker}. We adapt this claim-level construct specifically to upstream evidence delivery: reference answers are decomposed into claims and each visible context is checked for claim support, but no answer is generated and no generator-quality metrics are computed.

\textbf{Context normalization and chunking}. Comparisons between retrieval and long context-processing have emphasized the trade-off between answer quality, context length, and computation \cite{li-etal-2024-retrieval}. Chunk granularity itself has been studied through passages, sentences, and propositions: Dense X evaluates four dense retrievers and limits retrieved context to fixed token budgets, demonstrating that granularity affects both retrieval and downstream QA \cite{chen-etal-2024-dense}. Thus, neither token normalization nor multi-retriever chunking evaluation is new individually. Our distinction is to estimate paired chunker effects across sparse, dense, late-interaction, fused, and reranked pipelines, revealing when the effect of a chunker changes with retrieval architecture or dataset. 

\textbf{Interaction-aware evaluation}. IR evaluation has long recognized that system effects can vary across topics, motivating resampling and interaction-aware statistical analysis \cite{voorhees2017using}. Concurrent preprints apply factorial designs to compound-AI answer quality and to complementarity among document-, query-, and answer-side RAG interventions \cite{lukassen2026cafe, chong2026three}. Our scope is different. To our knowledge, this is the first large-scale factorial audit of upstream RAG evidence delivery that combines equal-token exposure with claim-level semantic recall and paired interventions across chunking, retrieval architecture, lexical fusion, and reranking. This design identifies not only average component effects, but also chunker–retriever compatibility, domain-conditioned sign reversals, and whether an intervention makes new reference claims visible or removes previously visible ones.

\section{Controlled Factorial Evaluation of RAG Components}
\subsection{Benchmarks}
We evaluate on five benchmarks spanning financial, legal, multi-document, meeting, and numerical reasoning tasks: FinanceBench \cite{islam2023financebench}, LegalBench-RAG \cite{pipitone2024legalbench}, MultiHop-RAG \cite{tang2024multihop}, QMSum \cite{zhong-etal-2021-qmsum}, and TAT-QA \cite{zhu-etal-2021-tat}. Table~\ref{tab:datasets} summarizes the task,
evaluation subset, document count, and question count for each benchmark.

\begin{table*}[t]
\centering
\caption{Evaluation datasets.}
\label{tab:datasets}
\small
\begin{tabularx}{\textwidth}{@{}lXrr@{}}
\toprule
\textbf{Benchmarks} &
\textbf{Task and evaluation subset} &
\textbf{Documents} &
\textbf{Questions} \\
\midrule
FinanceBench \citep{islam2023financebench}
& Financial-report QA; public 150-question set
& 11,948 & 150 \\
LegalBench-RAG \citep{pipitone2024legalbench}
& Legal retrieval; complete frozen archive
& 714 & 6,889 \\
MultiHop-RAG \citep{tang2024multihop}
& Multi-document news QA; non-null queries
& 609 & 2,255 \\
QMSum \citep{zhong-etal-2021-qmsum}
& Query-focused meeting summarization
& 35 & 244 \\
TAT-QA \citep{zhu-etal-2021-tat}
& Financial table-and-text QA; gold test set
& 277 & 1,660 \\
\midrule
\textbf{Total} & & \textbf{13,583} & \textbf{11,198} \\
\bottomrule
\end{tabularx}
\end{table*}

\subsection{Factorial Component Grid}
\label{sec:factorial-grid}

A configuration is $x=(c,r,z)$, comprising a chunker $c$, first-stage
retrieval condition $r$, and reranking condition $z$. As summarized in
Table~\ref{tab:component-grid}, we evaluate the complete
$4 \times 13 \times 4$ factorial grid rather than selecting a small number of end-to-end pipelines. Every configuration is evaluated on every dataset at five equal-token context capacities.

\begin{table*}[t]
\centering
\caption{RAG components evaluated in the factorial experiment.
The pipeline grid contains $4\times13\times4=208$ configurations,
each evaluated at five context capacities.}
\label{tab:component-grid}
\small
\setlength{\tabcolsep}{6pt}
\renewcommand{\arraystretch}{1.2}
\begin{tabularx}{\textwidth}{@{} l l >{\raggedright\arraybackslash}X c @{}}
\toprule
\textbf{Component} & \textbf{Group} & \textbf{Variants} & \textbf{Levels} \\
\midrule
Chunking & & Fixed-256, Fixed-512, Sentence-512, Semantic-512 & 4 \\
\midrule
Retrieval & Sparse & BM25 & 13 \\
          & Dense & EmbeddingGemma-300M, Qwen3-Embedding-0.6B,
                    GTE-ModernBERT, LFM2.5-Embedding-350M & \\
          & Late interaction & GTE-ModernColBERT, LFM2.5-ColBERT-350M & \\
          & Fusion & BM25--RRF with each of the six neural retrievers & \\
\midrule
Reranking & & None, GTE-Reranker-ModernBERT, Qwen3-Reranker-0.6B,
              Llama-Nemotron-Rerank-1B-v2 & 4 \\
\midrule
Context capacity & & 256, 512, 1,024, 2,048, 4,096 visible content tokens & 5 \\
\bottomrule
\end{tabularx}
\end{table*}

All retrievers return at most 20 candidates. Rerankers reorder this fixed set
and cannot introduce new fragments, whereas fusion may change candidate
membership. The cutoff bounds reranking by construction: evidence below rank 20
is invisible to every downstream condition, so our reranker effects are lower
bounds on what an unrestricted pool would allow. Context is normalized by tokens rather than by $k$. Ranked chunks are added until the capacity is reached, and the remaining budget is filled with an exact prefix of the boundary chunk. This prevents differences in chunk length
from changing how much text the evaluator sees.

We group first-stage retrieval into three architecture families---sparse, dense, and late interaction---and treat BM25--RRF fusion separately, since fusion is an
intervention applied to a neural retriever rather than a distinct architecture.
Section~\ref{sec:fusion-results} analyses it as a paired contrast against each
matched neural parent; averaging over six parents would conflate architecture
with fusion, so it is excluded from the chunker~$\times$~family analysis.

\subsection{Claim-level outcomes and paired substitutions}
\label{sec:claim-substitutions}
We adapt RAGChecker's atomic-claim evaluation to retrieval only. In \textbf{Stage~1}, reference answers and official supports are used once to construct \(38{,}685\) question-level reference claims. In \textbf{Stage~2}, a pointwise judge receives only the question, reference claims, and one retrieved fragment, returning one Boolean support decision per claim. It does not observe the dataset, pipeline identity, rank, score, capacity, reference answer, or official evidence. We generate no answers and compute no generator-quality metrics. Across the grid, Stage~2 comprises \(5{,}441{,}601\) fragment-evaluation requests and \(18{,}679{,}678\) claim-level support decisions.

The judge is \texttt{google/gemma-4-31B-it},
with reasoning disabled, temperature \(0\), and a fixed decoding seed. Prompts and schemas are given in Appendix~\ref{app:evaluation-prompts}.

For dataset $d$ and question $q$, let $G_{d,q}$ be the set of reference
claims. A pipeline configuration $x=(c,r,z)$ consists of a chunker $c$, a
first-stage retriever $r$, and a reranker $z$. Let $V_{d,q}(x,b)$ be the set
of fragments visible under $x$ at a context capacity of $b$ tokens: the
complete chunks that fit, plus the prefix of the boundary chunk. Writing
$f \models g$ when fragment $f$ supports claim $g$, our primary outcome is
question-level claim recall:
\begin{equation}
\begin{aligned}
Y_{d,q}(x,b)
&=
\frac{1}{|G_{d,q}|}
\sum_{g\in G_{d,q}}
\\[-2pt]
&\quad
\mathbf{1}\!\left[
\exists f\in V_{d,q}(x,b): f \models g
\right],
\end{aligned}
\label{eq:claim-recall}
\end{equation}
where $\mathbf{1}[\cdot]$ is 1 if the condition holds and 0 otherwise. A
claim is therefore covered when at least one visible fragment supports it.

We do not report fragment precision: the number of visible fragments varies
with chunk size at fixed capacity, so precision is not comparable across the
chunker substitutions we estimate.

We estimate component effects using paired substitutions. For example, the
effect of replacing chunker $c$ with $c'$ is
\begin{equation}
\begin{aligned}
\Delta^{c'\leftarrow c}_{d,q,r,z,b}
&=
Y_{d,q}(c',r,z,b)
\\[-2pt]
&\quad -
Y_{d,q}(c,r,z,b).
\end{aligned}
\label{eq:paired-effect}
\end{equation}

The question, dataset, retriever, reranker, and capacity are identical on both
sides; only the chunker changes. Retrieval, fusion, and reranking effects are
defined analogously, and interactions are differences between paired effects:
whether the same substitution behaves differently under sparse, dense, or
late-interaction retrieval. Every effect is reported against a fixed baseline---Fixed-512, BM25, the matched neural parent, and no reranker---so a positive value always means the named condition delivers more claim coverage.

Questions are weighted equally within each dataset, the five datasets equally in
pooled estimates, and capacities and unchanged component levels evenly across
the grid. Confidence intervals use 2,000 deterministic paired bootstrap
replicates with seed 42, resampling questions within datasets and hierarchically
for pooled estimates. Our causal interpretation is local to substitutions within
this frozen grid; it implies neither universal component effects nor
answer-level correctness.

A blinded human audit of 100 judge-positive and 100 judge-negative decisions confirmed all negatives but only 68 of the positives: the judge rarely misses support but grants it too readily (Appendix~\ref{app:audit}).

Complete model and retrieval configurations, including representations,
indexing settings, and inference parameters, are provided in
Appendix~\ref{app:model-configuration}.

\section{Results}
\label{sec:results}
The factorial analysis reveals a clear asymmetry between upstream and
downstream interventions. Chunking and fusion effects vary across datasets and retrieval regimes, whereas learned reranking remains beneficial after nearly every upstream configuration.

\subsection{Chunk Geometry Does Not Determine the Best Chunker}
\label{sec:chunker-results}
Dataset manifests reveal substantially different evidence geometry. In QMSum,
only 4\% of official evidence spans are fully contained within a Fixed-256
chunk, compared with 17\% for Fixed-512 and 19\% for Sentence-512. A reference
span consequently touches 5.57 Fixed-256 chunks on average, compared with
3.27 Fixed-512 chunks. Evidence in MultiHop-RAG and TAT-QA, by contrast, is
usually contained within a single chunk.

\begin{figure*}[!t]
    \centering
    \includegraphics[width=0.78\textwidth]
    {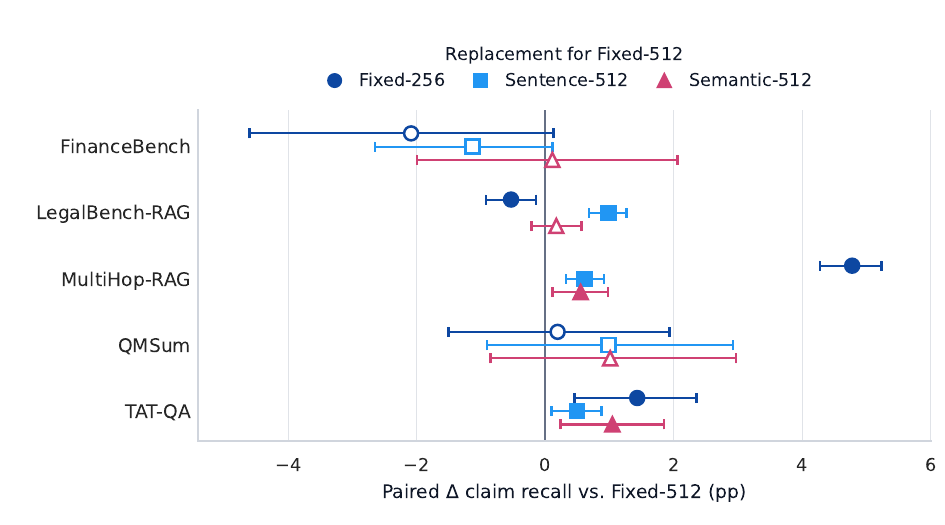}
    \caption{\textbf{The effect of replacing Fixed-512 varies across datasets.}
Points show paired changes in claim recall, averaged equally across the
sparse, dense, and late-interaction retrieval families and across context
capacities, with reranking disabled. BM25--RRF fusion conditions are
excluded (Section~\ref{sec:factorial-grid}). Error bars denote 95\%
paired-bootstrap confidence intervals; filled markers indicate intervals
that exclude zero.}
    \label{fig:dataset-chunker}
\end{figure*}

These intrinsic differences do not produce a consistent chunker ranking.
Figure~\ref{fig:dataset-chunker} reports paired changes in claim recall for
each chunker substitution relative to Fixed-512. The direction and magnitude
of these effects vary across datasets, and no alternative dominates
universally. QMSum makes the disconnect concrete: it has the worst Fixed-256
containment of any dataset, yet Fixed-256 improves claim recall there under
dense retrieval (Section~\ref{sec:chunker-retrieval-results}). Geometry
describes the representation given to retrieval; whether it helps depends on
the retriever that consumes it.

\subsection{Chunking and Retrieval Are Complementary}
\label{sec:chunker-retrieval-results}
\begin{figure*}[!t]
    \centering
    \includegraphics[width=0.92\textwidth]
    {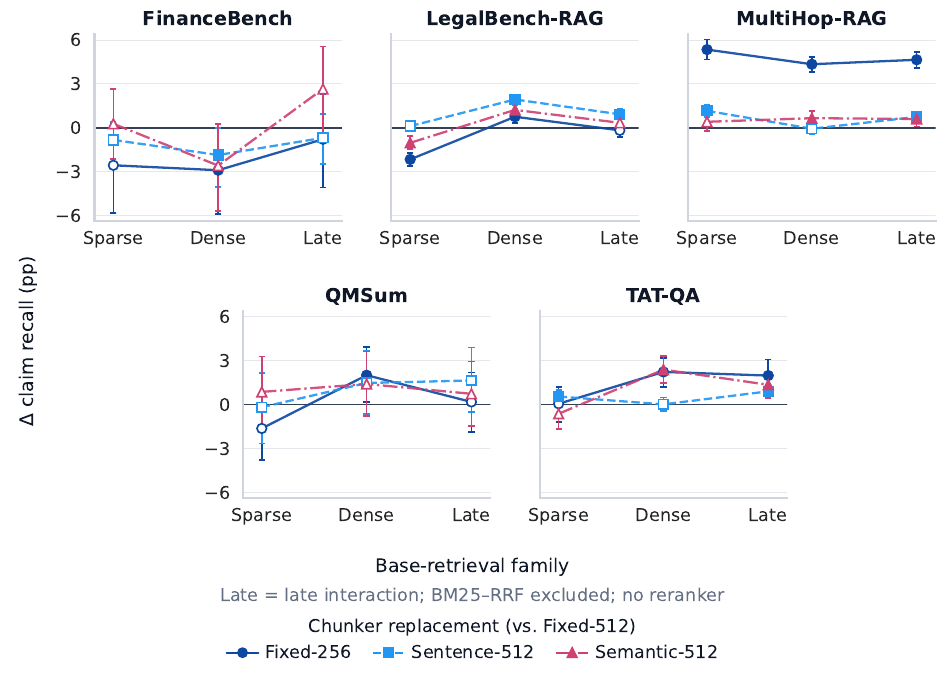}
    \caption{
    \textbf{Chunker effects depend on retrieval family and dataset.}
    Each panel shows one dataset. Lines represent chunker replacements
    relative to Fixed-512, while the horizontal axis varies the retrieval
    family. Points show paired changes in claim recall, averaged across
    context capacities and equally across models within each family, with
    reranking disabled. Error bars denote 95\% paired-bootstrap confidence
    intervals; filled markers indicate intervals excluding zero.
    }
    \label{fig:chunker-retrieval}
\end{figure*}

The effect of a chunking choice depends on the retriever that consumes its
output. Figure~\ref{fig:chunker-retrieval} compares each chunker with Fixed-512
under sparse, dense, and late-interaction retrieval, with reranking disabled.
Effects are averaged across the five capacities and equally across models within
each family.

On FinanceBench, Semantic-512 changes claim recall by $+0.27$ percentage points
under sparse retrieval, $-2.59$ under dense, and $+2.65$ under late interaction,
a late-interaction-minus-dense interaction of $+5.24$ points $[2.37,\,8.23]$. 

The pattern also holds within matched backbones, so it does not come from
averaging four dense models against two late-interaction ones: the effect
rises from $-3.1$ to $+1.4$ for GTE and from $+1.6$ to $+3.9$ for LFM2.5
when moving from dense to late interaction
(Figure~\ref{fig:appendix-chunker-models}).

Reversals occur elsewhere too. On LegalBench-RAG, Fixed-256 changes recall by
$-2.17$ under sparse but $+0.75$ under dense, an interaction of $+2.92$
$[2.50,\,3.30]$; on QMSum the same substitution gives $-1.63$ and $+2.01$, an
interaction of $+3.64$ $[1.47,\,5.86]$.

MultiHop-RAG bounds the claim: Fixed-256 helps under sparse ($+5.34$), dense
($+4.34$), and late interaction ($+4.64$). Its evidence is short and almost
always sits inside one chunk, so smaller chunks concentrate it rather than
splitting it, and every family benefits. Component effects are conditional, not
arbitrary: where evidence geometry is uniform across a corpus, a chunker choice
can transport.

Overall, chunker effects change direction across retriever families in four
of the five datasets. This means that a chunker should not be judged on its
own: whether it helps depends on the retriever used with it.

\subsection{BM25 Fusion Is Conditional on the Upstream Pipeline}
\label{sec:fusion-results}

\begin{figure*}[!t]
    \centering
    \includegraphics[
        width=0.82\textwidth
    ]{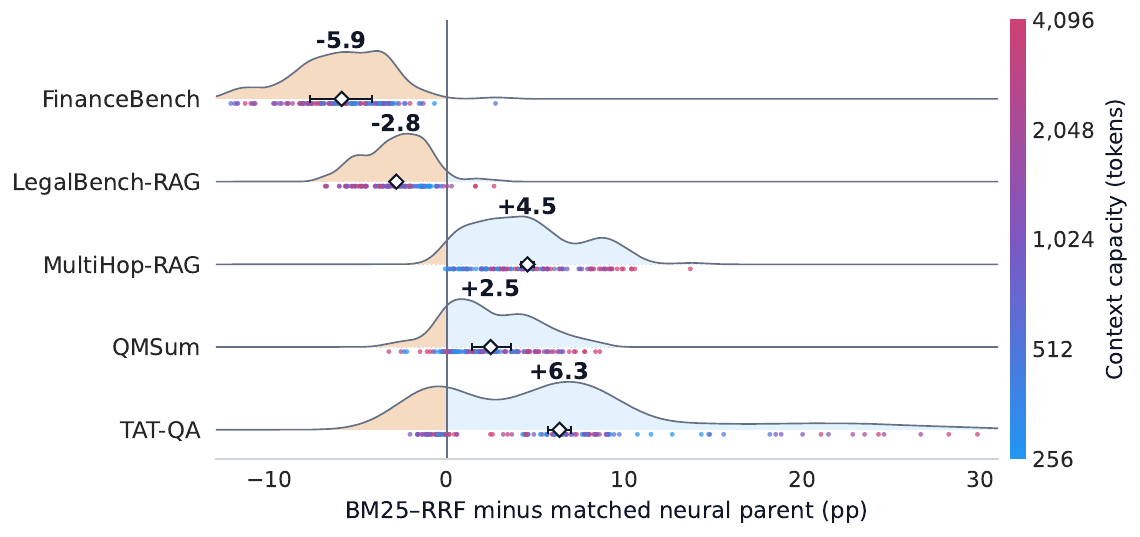}
    \caption{
    \textbf{BM25 fusion has dataset- and pipeline-dependent effects.}
    Each rug mark represents one fixed chunker, neural parent, and context
    capacity. Ridges summarize paired changes in claim recall across the
    tested conditions. Diamonds and lines show dataset-level mean effects
    and paired-bootstrap 95\% confidence intervals.
    }
    \label{fig:fusion-interaction}
\end{figure*}

Figure~\ref{fig:fusion-interaction} compares each BM25--RRF condition
with its exact neural parent while holding the dataset, chunker, context
capacity, and no-reranker condition fixed. Averaged over the six matched
neural parents and four chunkers, fusion exhibits a dataset-level sign
reversal: claim recall decreases by $5.92$ percentage points on
FinanceBench and $2.85$ points on LegalBench-RAG, but increases by
$4.53$ points on MultiHop-RAG, $2.46$ points on QMSum, and $6.33$
points on TAT-QA.

The reversal is not driven by one parent model. On FinanceBench and
LegalBench-RAG, none of the six neural retrievers improves after fusion under
any chunker; on MultiHop-RAG, all six improve under every chunker, with five
or six on QMSum and four or five on TAT-QA. The same matched intervention
reliably harms two datasets and helps three. Magnitude is less even: on
TAT-QA, fusion with LFM Dense gains 18--21 points, several times any other
parent, so that dataset's $+6.33$ mean rests largely on one model pair
(Appendix~\ref{app:complete-results}).

Averaging these opposing effects produces a pooled gain of only $0.91$
points, with a 95\% confidence interval spanning zero
$[-3.09,\,4.82]$. This pooled estimate conceals a qualitative
interaction: BM25 fusion changes not only in magnitude but also in
direction across datasets. Fusion should therefore be treated as a
domain-conditioned intervention rather than a generally beneficial
retrieval enhancement.

\begin{figure*}[t]
    \centering
    \includegraphics[width=0.90\textwidth]
    {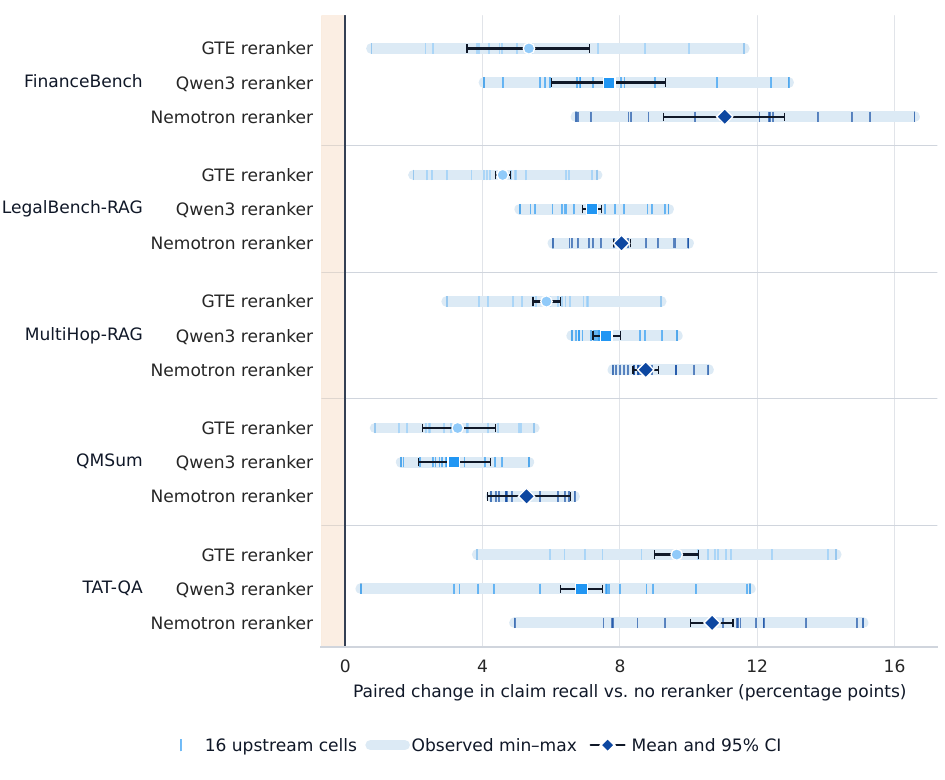}
    \caption{\textbf{Learned reranking improves claim recall across upstream
configurations and datasets.} Each row compares one reranker with no
reranker. Pale segments show the observed minimum--maximum effect across 16
upstream configurations (four chunkers $\times$ four upstream groups: sparse,
dense, late interaction, and fusion), and small ticks mark the individual
configurations. Colored markers show dataset-level paired means; black
whiskers denote 95\% paired-bootstrap confidence intervals.}
    \label{fig:reranking-robustness}
\end{figure*}

\subsection{Net Effects Conceal Claim-Level Transitions}
\label{sec:transition-results}

\begin{figure*}[t]
    \centering
    \includegraphics[width=\textwidth]
        {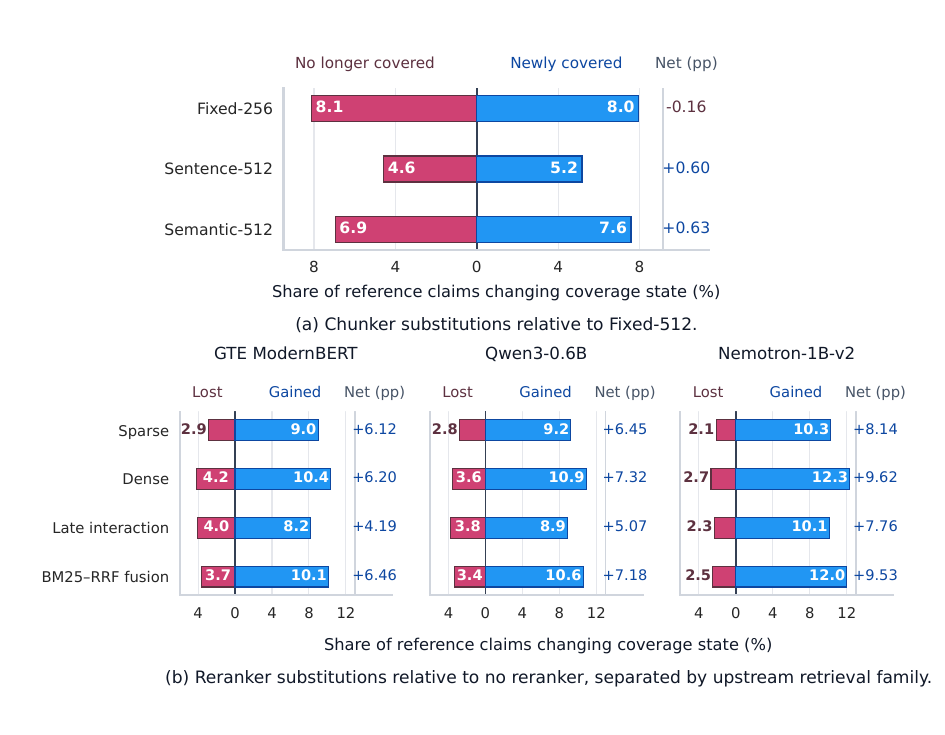}
    \caption{
        \textbf{Component substitutions change which reference claims are covered.}
        Blue bars show newly covered claims and pink bars show claims no
        longer covered. Net changes are reported in percentage points.
        Chunker effects are averaged across datasets, capacities, retrievers,
        and rerankers. Reranker effects are averaged across datasets,
        capacities, chunkers, and the models within each retrieval family.
    }
    \label{fig:claim-transitions}
\end{figure*}

\subsection{Reranking Is Robust to Upstream Pipeline Choices}
\label{sec:reranking-results}
Unlike chunking and fusion, reranking produces positive effects in nearly every
tested configuration. Figure~\ref{fig:reranking-robustness} compares each
learned reranker with no reranker, holding the dataset, question, chunker,
first-stage retriever, and capacity fixed. Averaged equally across datasets and
retrieval families, GTE-Reranker-ModernBERT improves claim recall by $+5.74$ percentage
points $[4.10,\,7.87]$, Qwen3-Reranker-0.6B by $+6.50$ $[4.73,\,7.68]$, and
Llama-Nemotron-Rerank-1B-v2 by $+8.76$ $[6.83,\,10.51]$.

The consistency holds below the pooled average. All 240
dataset~$\times$~chunker~$\times$~retrieval-family~$\times$~reranker
comparisons are positive (here fusion counts as a fourth upstream group, since
reranking is applied after it), as are 776 of 780 cells at the level of
individual retrievers; the four exceptions are small and localized. The
Nemotron reranker is positive on every dataset, from $+5.28$ on QMSum to
$+11.05$ on FinanceBench, and varies with capacity $+7.46$ at 256 tokens,
$+11.30$ at 1,024, $+5.15$ at 4,096---without reversing. The fixed pool
explains the shape: at 256 tokens few chunks fit whatever their order, at
4,096 much of the top 20 is visible whatever the ranking, so reordering
matters most in between.

Reranking differs structurally from the preceding interventions: it reorders a
fixed pool rather than changing the chunk representation or adding a retrieval
source. Under a constrained budget it can lift evidence above the visibility
threshold without depending on a particular chunker--retriever pairing. Within
our frozen grid it is therefore more stable than chunking or fusion---a
conclusion local to the evaluated pools, rerankers, datasets, and capacities,
not a claim that every reranker helps. Claim recall also ignores order within
the visible context: a claim counts as covered wherever it appears. Reranking
changes where evidence sits, and generators are sensitive to position
\citep{liu-etal-2024-lost}, so a gain in delivered evidence need not become an equal gain in answer quality.

Aggregate recall changes do not reveal which claims change coverage state.
We therefore decompose each paired intervention into two mutually exclusive
transitions: claims that become covered under the intervention and claims
that cease to be covered. Their difference recovers the net recall effect:
\begin{equation}
\Delta \mathrm{Recall}
=
P(0\!\rightarrow\!1)-P(1\!\rightarrow\!0).
\label{eq:claim-transitions}
\end{equation}
Figure~\ref{fig:claim-transitions}a reports chunker transitions under
the complete-grid estimand, averaging across rerankers as well as retrievers
and capacities; the chunker effects in
Section~\ref{sec:chunker-retrieval-results} instead condition on the
no-reranker setting, so the two are not numerically identical.
Figure~\ref{fig:claim-transitions}b conditions reranker transitions
on the upstream retrieval family, since a reranker is defined only relative
to a first-stage ranking. All estimates weight capacities and datasets
equally.

Replacing Fixed-512 with Fixed-256 illustrates why a near-zero average effect
need not imply that the intervention is inconsequential. Fixed-256 newly covers 7.95\% of claims but no longer covers 8.12\%, a net change of only $-0.16$ percentage points (95\% CI $[-3.10,\,2.64]$; computed from unrounded shares). Thus, approximately 16.1\% of claims change
coverage state even though aggregate recall changes little. The substitution
changes which evidence is visible rather than uniformly improving or
degrading coverage.

Reranking produces a qualitatively different pattern. Across every reranker
and retrieval family, newly covered claims outnumber claims no longer
covered. The Nemotron reranker yields the largest net improvement in all four families:
$+8.14$ points with sparse retrieval, $+9.62$ with dense retrieval,
$+7.76$ with late interaction, and $+9.53$ with BM25--RRF fusion.
Its newly covered share ranges from 10.10\% to 12.30\%, whereas only
2.15\%--2.69\% of claims cease to be covered. The GTE and Qwen3 rerankers are also
repair-dominant, although their gains are consistently smaller. For all
three rerankers, the smallest net improvement occurs after late-interaction
retrieval, suggesting that stronger first-stage retrieval leaves less
uncovered evidence for reranking to recover.

These results show that net recall can conceal materially different effect
compositions. Chunking may exchange one set of visible claims for another,
whereas reranking predominantly adds coverage in this grid. Transition
analysis describes how coverage changes under a controlled substitution; it
does not by itself identify the mechanism producing that change.






\section{Discussion}
\label{sec:discussion}

\subsection{Component Quality Is Relational}
The pattern in our results is not uniform variance. Chunking and fusion change which candidates exist; reranking only reorders a fixed pool. The interventions that change the representation are the ones whose sign depends on what consumes it, while the one that leaves the candidate set alone transports across upstream regimes. A component's transportability tracks how much of the pipeline it changes. This qualifies our third finding: reranking may be more stable because it is a smaller intervention, not because reordering is inherently more reliable
than representation.

\subsection{Implications for Evaluation}
Three evaluation practices follow for studies of evidence delivery. Report
chunker results together with the retriever they were measured against, since a chunker effect without its retrieval family cannot be interpreted. Compare fusion against its matched neural parent on each target domain; our pooled estimate of $+0.91$ points describes none of the five datasets. And report sign-consistency counts alongside pooled means, which otherwise cannot distinguish a small effect from opposing large ones.

These practices concern how evidence delivery is measured. Whether the same component choices improve generated answers is a separate question our design does not test. What our results do show is that a leaderboard cannot say which component to change next: the answer depends on the dataset and on what sits either side of the component.

\section{Conclusion}
\label{sec:conclusion}

We presented a controlled factorial evaluation of RAG evidence delivery
across chunking, retrieval, fusion, reranking, and context capacity. Rather
than ranking complete pipelines, we estimated paired component substitutions
while holding the remaining pipeline fixed and controlling visible context by
token capacity.

The results show that component effects are conditional. The effect of a
chunker depends on the retriever that consumes its output, and BM25--RRF
fusion helps on some datasets while harming others. Reranking improves claim
recall in nearly every configuration we test, with smaller gains after
late-interaction retrieval. Claim-transition analysis further shows that
similar net effects can hide very different changes: chunking often exchanges
which claims are covered, whereas reranking mostly adds coverage.

For evidence delivery, these findings argue against treating RAG components
as independently rankable modules. Evaluation should combine equal-context
comparison, paired substitutions, interaction analysis, and claim-level
diagnostics, so that it shows not only which pipeline performs best but which
components drive the difference and under what conditions.

\FloatBarrier
\section*{Limitations}
\label{sec:limitations}

Our conclusions are local to the five datasets, component implementations,
candidate pools, context capacities, and retrieval evaluator used in this
study. The factorial design identifies controlled effects within this frozen
grid, but it does not establish that the same effects will hold for other
domains, models, indexing strategies, or context windows. Candidate pools are
capped at the first-stage top 20 (Section~\ref{sec:factorial-grid}), so we
cannot measure the ceiling an unrestricted pool would permit.

We evaluate evidence delivery rather than generated answers. Claim recall
indicates whether retrieved fragments contain reference claims, but it does not measure answer correctness, faithfulness, fluency, or downstream
reasoning. Delivering a claim is necessary for grounding an answer in it, not sufficient: generators differ in how well they use the evidence they receive. Testing whether the component effects reported here carry over to answer quality, using several generators on a subset of the grid, is the most direct next step.

The same frozen model constructs the reference claims and judges support, so the judge may more readily confirm claims phrased the way it would phrase them. A blinded audit confirmed 68 of 100 judge-positive and all 100 judge-negative decisions (Appendix~\ref{app:audit}), so the judge is permissive and absolute claim recall is overstated. Paired effects are
affected only if the false-positive rate differs between compared
conditions---for example, if reranked contexts expose the judge to more fragments that are on-topic but do not support the claim. A larger audit stratified by chunker, reranker, and claim type would bound this more tightly.

Support is judged one fragment at a time, which interacts with chunk size in
two opposite ways. Evidence split across fragments cannot be combined, so a
claim whose support crosses a chunk boundary is undercounted, as can occur in
MultiHop-RAG and TAT-QA; this penalizes finer chunking. At the same time,
smaller chunks yield more fragments within a fixed capacity, each another
chance for a false positive; this favors finer chunking. Because the number
of fragments depends only on the chunker and capacity, this effect is the
same on both sides of every reranking and fusion contrast and cancels in the
chunker~$\times$~retrieval-family interactions. It can bias chunker main
effects, such as Fixed-256 against Fixed-512, in a direction the audit cannot
determine.

Retrieval implementations are not symmetric. Late-interaction candidates come
from approximate FastPLAID search with 4-bit residual compression, whereas
dense retrieval is exact and exhaustive, so part of any dense versus
late-interaction difference may reflect implementation rather than
architecture. The families are also unbalanced: four dense models against two
late-interaction models. Matched GTE and LFM2.5 backbones show the same
direction (Section~\ref{sec:chunker-retrieval-results}), which addresses model
composition but not search approximation; repeating the comparison with exact
MaxSim retrieval would separate the two.

Finally, equal-token capacity controls context exposure but does not capture
all deployment costs. Latency, index size, retrieval throughput, reranking
cost, and generator sensitivity to evidence ordering remain outside the
present analysis.


\bibliography{custom}

@inproceedings{es-etal-2024-ragas,
    title = "{RAGA}s: Automated Evaluation of Retrieval Augmented Generation",
    author = "Es, Shahul  and
      James, Jithin  and
      Espinosa Anke, Luis  and
      Schockaert, Steven",
    editor = "Aletras, Nikolaos  and
      De Clercq, Orphee",
    booktitle = "Proceedings of the 18th Conference of the European Chapter of the Association for Computational Linguistics: System Demonstrations",
    month = mar,
    year = "2024",
    address = "St. Julians, Malta",
    publisher = "Association for Computational Linguistics",
    url = "https://aclanthology.org/2024.eacl-demo.16/",
    doi = "10.18653/v1/2024.eacl-demo.16",
    pages = "150--158"
}

@inproceedings{saad-falcon-etal-2024-ares,
    title = "{ARES}: An Automated Evaluation Framework for Retrieval-Augmented Generation Systems",
    author = "Saad-Falcon, Jon  and
      Khattab, Omar  and
      Potts, Christopher  and
      Zaharia, Matei",
    editor = "Duh, Kevin  and
      Gomez, Helena  and
      Bethard, Steven",
    booktitle = "Proceedings of the 2024 Conference of the North American Chapter of the Association for Computational Linguistics: Human Language Technologies (Volume 1: Long Papers)",
    month = jun,
    year = "2024",
    address = "Mexico City, Mexico",
    publisher = "Association for Computational Linguistics",
    url = "https://aclanthology.org/2024.naacl-long.20/",
    doi = "10.18653/v1/2024.naacl-long.20",
    pages = "338--354"
}

@inproceedings{min-etal-2023-factscore,
    title = "{FA}ct{S}core: Fine-grained Atomic Evaluation of Factual Precision in Long Form Text Generation",
    author = "Min, Sewon  and
      Krishna, Kalpesh  and
      Lyu, Xinxi  and
      Lewis, Mike  and
      Yih, Wen-tau  and
      Koh, Pang  and
      Iyyer, Mohit  and
      Zettlemoyer, Luke  and
      Hajishirzi, Hannaneh",
    editor = "Bouamor, Houda  and
      Pino, Juan  and
      Bali, Kalika",
    booktitle = "Proceedings of the 2023 Conference on Empirical Methods in Natural Language Processing",
    month = dec,
    year = "2023",
    address = "Singapore",
    publisher = "Association for Computational Linguistics",
    url = "https://aclanthology.org/2023.emnlp-main.741/",
    doi = "10.18653/v1/2023.emnlp-main.741",
    pages = "12076--12100"
}

@inproceedings{hu-etal-2024-knowledge,
    title = "Knowledge-Centric Hallucination Detection",
    author = "Hu, Xiangkun  and
      Ru, Dongyu  and
      Qiu, Lin  and
      Guo, Qipeng  and
      Zhang, Tianhang  and
      Xu, Yang  and
      Luo, Yun  and
      Liu, Pengfei  and
      Zhang, Yue  and
      Zhang, Zheng",
    editor = "Al-Onaizan, Yaser  and
      Bansal, Mohit  and
      Chen, Yun-Nung",
    booktitle = "Proceedings of the 2024 Conference on Empirical Methods in Natural Language Processing",
    month = nov,
    year = "2024",
    address = "Miami, Florida, USA",
    publisher = "Association for Computational Linguistics",
    url = "https://aclanthology.org/2024.emnlp-main.395/",
    doi = "10.18653/v1/2024.emnlp-main.395",
    pages = "6953--6975"
}

@inproceedings{ru2024ragchecker,
  title     = {{RAGChecker}: A Fine-grained Framework for Diagnosing
               Retrieval-Augmented Generation},
  author    = {Ru, Dongyu and Qiu, Lin and Hu, Xiangkun and Zhang, Tianhang
               and Shi, Peng and Chang, Shuaichen and Cheng, Jiayang and
               Wang, Cunxiang and Sun, Shichao and Li, Huanyu and Zhang, Zizhao
               and Wang, Binjie and Jiang, Jiarong and He, Tong and Wang, Zhiguo
               and Liu, Pengfei and Zhang, Yue and Zhang, Zheng},
  booktitle = {Advances in Neural Information Processing Systems 37
               (Datasets and Benchmarks Track)},
  volume    = {37},
  pages     = {21999--22027},
  year      = {2024}
}

@inproceedings{li-etal-2024-retrieval,
    title = "Retrieval Augmented Generation or Long-Context {LLM}s? A Comprehensive Study and Hybrid Approach",
    author = "Li, Zhuowan  and
      Li, Cheng  and
      Zhang, Mingyang  and
      Mei, Qiaozhu  and
      Bendersky, Michael",
    editor = "Dernoncourt, Franck  and
      Preo{\c{t}}iuc-Pietro, Daniel  and
      Shimorina, Anastasia",
    booktitle = "Proceedings of the 2024 Conference on Empirical Methods in Natural Language Processing: Industry Track",
    month = nov,
    year = "2024",
    address = "Miami, Florida, US",
    publisher = "Association for Computational Linguistics",
    url = "https://aclanthology.org/2024.emnlp-industry.66/",
    doi = "10.18653/v1/2024.emnlp-industry.66",
    pages = "881--893"
}

@inproceedings{chen-etal-2024-dense,
    title = "Dense {X} Retrieval: What Retrieval Granularity Should We Use?",
    author = "Chen, Tong  and
      Wang, Hongwei  and
      Chen, Sihao  and
      Yu, Wenhao  and
      Ma, Kaixin  and
      Zhao, Xinran  and
      Zhang, Hongming  and
      Yu, Dong",
    editor = "Al-Onaizan, Yaser  and
      Bansal, Mohit  and
      Chen, Yun-Nung",
    booktitle = "Proceedings of the 2024 Conference on Empirical Methods in Natural Language Processing",
    month = nov,
    year = "2024",
    address = "Miami, Florida, USA",
    publisher = "Association for Computational Linguistics",
    url = "https://aclanthology.org/2024.emnlp-main.845/",
    doi = "10.18653/v1/2024.emnlp-main.845",
    pages = "15159--15177"
}

@article{voorhees2017using,
  author  = {Voorhees, Ellen M. and Samarov, Daniel V. and Soboroff, Ian},
  title   = {Using Replicates in Information Retrieval Evaluation},
  journal = {ACM Transactions on Information Systems},
  volume  = {36},
  number  = {2},
  pages   = {12:1--12:21},
  year    = {2017},
  doi     = {10.1145/3086701}
}

@article{lukassen2026cafe,
  title   = {{CAFE}: A {Compound-AI} Factorial Evaluation Framework},
  author  = {Lukassen, Fabian and Weisser, Christoph and Kneib, Thomas and
             Silbersdorff, Alexander},
  journal = {arXiv preprint arXiv:2607.10380},
  year    = {2026}
}

@article{chong2026three,
  title   = {Three Sides of Retrieval: Factorial Evidence for Document-Side,
             Query-Side, and Answer-Side Complementarity in {RAG}},
  author  = {Chong, Ng ST},
  journal = {arXiv preprint arXiv:2607.24781},
  year    = {2026}
}

@article{islam2023financebench,
  title   = {{FinanceBench}: A New Benchmark for Financial Question Answering},
  author  = {Islam, Pranab and Kannappan, Anand and Kiela, Douwe and Qian,
             Rebecca and Scherrer, Nino and Vidgen, Bertie},
  journal = {arXiv preprint arXiv:2311.11944},
  year    = {2023}
}

@article{pipitone2024legalbench,
  title   = {{LegalBench-RAG}: A Benchmark for Retrieval-Augmented Generation
             in the Legal Domain},
  author  = {Pipitone, Nicholas and Alami, Ghita Houir},
  journal = {arXiv preprint arXiv:2408.10343},
  year    = {2024}
}

@article{tang2024multihop,
  title   = {{MultiHop-RAG}: Benchmarking Retrieval-Augmented Generation for
             Multi-Hop Queries},
  author  = {Tang, Yixuan and Yang, Yi},
  journal = {arXiv preprint arXiv:2401.15391},
  year    = {2024}
}

@inproceedings{zhong-etal-2021-qmsum,
    title = "{QMS}um: A New Benchmark for Query-based Multi-domain Meeting Summarization",
    author = "Zhong, Ming  and
      Yin, Da  and
      Yu, Tao  and
      Zaidi, Ahmad  and
      Mutuma, Mutethia  and
      Jha, Rahul  and
      Awadallah, Ahmed Hassan  and
      Celikyilmaz, Asli  and
      Liu, Yang  and
      Qiu, Xipeng  and
      Radev, Dragomir",
    editor = "Toutanova, Kristina  and
      Rumshisky, Anna  and
      Zettlemoyer, Luke  and
      Hakkani-Tur, Dilek  and
      Beltagy, Iz  and
      Bethard, Steven  and
      Cotterell, Ryan  and
      Chakraborty, Tanmoy  and
      Zhou, Yichao",
    booktitle = "Proceedings of the 2021 Conference of the North American Chapter of the Association for Computational Linguistics: Human Language Technologies",
    month = jun,
    year = "2021",
    address = "Online",
    publisher = "Association for Computational Linguistics",
    url = "https://aclanthology.org/2021.naacl-main.472/",
    doi = "10.18653/v1/2021.naacl-main.472",
    pages = "5905--5921"
}

@inproceedings{zhu-etal-2021-tat,
    title = "{TAT}-{QA}: A Question Answering Benchmark on a Hybrid of Tabular and Textual Content in Finance",
    author = "Zhu, Fengbin  and
      Lei, Wenqiang  and
      Huang, Youcheng  and
      Wang, Chao  and
      Zhang, Shuo  and
      Lv, Jiancheng  and
      Feng, Fuli  and
      Chua, Tat-Seng",
    editor = "Zong, Chengqing  and
      Xia, Fei  and
      Li, Wenjie  and
      Navigli, Roberto",
    booktitle = "Proceedings of the 59th Annual Meeting of the Association for Computational Linguistics and the 11th International Joint Conference on Natural Language Processing (Volume 1: Long Papers)",
    month = aug,
    year = "2021",
    address = "Online",
    publisher = "Association for Computational Linguistics",
    url = "https://aclanthology.org/2021.acl-long.254/",
    doi = "10.18653/v1/2021.acl-long.254",
    pages = "3277--3287"
}

@article{lipton2019research,
  title={Research for practice: troubling trends in machine-learning scholarship},
  author={Lipton, Zachary C and Steinhardt, Jacob},
  journal={Communications of the ACM},
  volume={62},
  number={6},
  pages={45--53},
  year={2019},
  publisher={ACM New York, NY, USA}
}

@article{liu-etal-2024-lost,
    title = "Lost in the Middle: How Language Models Use Long Contexts",
    author = "Liu, Nelson F.  and
      Lin, Kevin  and
      Hewitt, John  and
      Paranjape, Ashwin  and
      Bevilacqua, Michele  and
      Petroni, Fabio  and
      Liang, Percy",
    journal = "Transactions of the Association for Computational Linguistics",
    volume = "12",
    year = "2024",
    address = "Cambridge, MA",
    publisher = "MIT Press",
    url = "https://aclanthology.org/2024.tacl-1.9/",
    doi = "10.1162/tacl_a_00638",
    pages = "157--173"
}

\appendix

\section{Evaluation Prompts, Schemas, and Validation}
\label{app:evaluation-prompts}

This appendix reports the complete instructions used for reference-claim
construction and pointwise claim-support evaluation. Gemma 4 31B-IT was used
as reported in Section~\ref{sec:claim-substitutions}.
Thinking was disabled, temperature was $0$, top-$p$ was $1$, and the random
seed was $42$. Structured outputs were generated with strict JSON schemas
using the \texttt{guidance} backend. The static prompt text below is reproduced
verbatim; expressions enclosed in angle brackets denote values inserted
separately for each question or retrieved fragment.

\subsection{Reference-Claim Construction}
\label{app:claim-construction-prompt}

The first evaluation stage converted each benchmark reference answer into a set of standalone reference claims. Official benchmark evidence was supplied to ground the claims and retain provenance.

\begin{systemprompt}{Stage 1: Claim-construction system message}
You create reference claims for evaluating retrieved evidence. The user provides a question, reference answer, claim-coverage requirement, optional answer annotations, and labelled official evidence. Create a complete, non-redundant set of standalone atomic claims that follows the claim-coverage requirement.

Coverage comes before minimization. Include every material assertion, explanation, qualifier, comparison, and calculation required by the specified coverage. Remove a claim only when it repeats the same proposition and removing it does not reduce the required coverage.

Each claim must state one independently verifiable proposition and be understandable without the question, answer, other claims, or evidence. Resolve pronouns and preserve every necessary entity, relationship, date, unit, scope, qualifier, definition, and comparison direction. Keep an exception or limitation in the same claim as the proposition it qualifies; never separate their meanings.

For a prose answer, decompose every material assertion and explanation. For a short entity or scalar answer, combine the question and answer into standalone propositions; never write "the answer is X." For a calculated answer, create claims for the required operand facts and one final calculation claim containing the operation, operands, result, and unit or scale. If that result directly establishes a yes/no or comparison conclusion, include it in that calculation claim instead of repeating the result.

Use official evidence as grounding and provenance for claims needed to establish the reference answer. Do not create a claim merely to cite every supplied item: evidence may contain headings, bridge text, redundant context, adjacent rows, or distractors. Leave an item uncited when it adds no material proposition required by the answer. Ignore unrelated details, rebuttals, or counterarguments in the same item. In answer-first mode, evidence does not introduce extra claims.

Every claim must cite all and only the official evidence items that support it. evidence_ids may contain only supplied labels such as E001. Evidence IDs represent provenance, not dependencies between claims. Never put claim IDs in evidence_ids, evidence labels in claim text, or use outside knowledge. Before returning, verify completeness, atomicity, grounding, arithmetic, units, and non-redundancy. Remove any claim whose deletion would not reduce required answer or evidence coverage. Return only the required structure.
\end{systemprompt}

The corresponding user message was rendered from the following template.

\begin{userprompt}{Stage 1: User-message template}
QUESTION:
<question>

REFERENCE ANSWER:
<reference answer>

<optional reference-answer annotations>

CLAIM COVERAGE REQUIREMENT:
<coverage requirement>

ALLOWED OFFICIAL EVIDENCE IDS:
<E001, E002, ...>

OFFICIAL EVIDENCE:

[E001]
<official evidence text>

[E002]
<official evidence text>

...
\end{userprompt}

When benchmark annotations were available, they were inserted using the
following fields. Only available fields were included.

\begin{userprompt}{Optional reference-answer annotations}
REFERENCE ANSWER ANNOTATIONS:
Answer type: <answer type>
Answer unit or scale: <scale>
Official answer rationale:
<rationale>
Official derivation: <derivation>
Official facts:
- <fact>
...
\end{userprompt}

\paragraph{Coverage policies.}
FinanceBench, LegalBench-RAG, and QMSum used the following answer-first
coverage requirement.

\begin{userprompt}{Answer-first coverage requirement}
Represent every material assertion and explanation in the reference answer. Use official evidence and answer annotations to ground and validate those claims. Do not create claims from redundant, structural, incidental, or unrelated text.
\end{userprompt}

MultiHop-RAG and TAT-QA used the following evidence-fallback requirement.
This policy was used when short reference answers did not themselves express
all supporting operands or evidence requirements.

\begin{userprompt}{Evidence-fallback coverage requirement}
The reference answer alone does not contain the complete evidence requirements. Use the question, answer annotations, and official evidence to construct them. Represent every nonredundant evidence fact required to establish the answer.
\end{userprompt}

\subsubsection{Claim Output Schema}

Claim responses were generated under a strict JSON schema. At request time,
the \texttt{enum} under \texttt{evidence\_ids} was replaced by the exact set
of official evidence labels supplied for the question.

\begin{schemabox}{Stage 1: Claim-construction schema}
{
  "type": "object",
  "additionalProperties": false,
  "required": ["claims"],
  "properties": {
    "claims": {
      "type": "array",
      "minItems": 1,
      "items": {
        "type": "object",
        "additionalProperties": false,
        "required": [
          "claim_id",
          "text",
          "evidence_ids"
        ],
        "properties": {
          "claim_id": {
            "type": "string"
          },
          "text": {
            "type": "string"
          },
          "evidence_ids": {
            "type": "array",
            "minItems": 1,
            "items": {
              "type": "string",
              "enum": [
                "E001",
                "E002",
                "..."
              ]
            }
          }
        }
      }
    }
  }
}
\end{schemabox}

\subsection{Pointwise Claim-Support Evaluation}
\label{app:support-evaluation-prompt}

The second stage evaluated whether each retrieved fragment supported each
reference claim. Every request contained one retrieved fragment and all
reference claims for the corresponding question. Decisions were therefore
pointwise with respect to a single fragment: evidence from different
fragments could not be combined.

\begin{systemprompt}{Stage 2: Pointwise-support system message}
Decide whether the single retrieved chunk supports each reference claim. A claim is supported only when this chunk by itself entails the complete claim. Do not use outside knowledge, the question alone, or information from another chunk. A partial match is not enough.
For a calculated quantitative claim, mark it supported when the chunk contains every required input with the labels and units needed to interpret it, and the stated calculation follows correctly from those inputs; the derived result does not need to appear verbatim in the chunk. When the claim explicitly states a formula or operational definition, evaluate that stated formula or definition; do not replace it with a different conventional definition. Return exactly one decision for every reference claim in the required structure.
\end{systemprompt}

The corresponding user message was rendered as follows.

\begin{userprompt}{Stage 2: User-message template}
QUESTION:
<question>

REFERENCE CLAIMS:
[CL001] <claim text>
[CL002] <claim text>
...

RETRIEVED CHUNK:
[C001] <retrieved fragment>
\end{userprompt}

A \texttt{supported=true} decision therefore means that the single displayed
fragment entails the complete target claim by itself. A fragment that
supports another claim, or only part of the target claim, receives
\texttt{supported=false} for that target claim.

\subsubsection{Support Output Schema}

For a request containing $N$ reference claims, both \texttt{minItems} and
\texttt{maxItems} were set to $N$. The \texttt{claim\_id} enumeration was
also replaced by the exact claim identifiers supplied in that request.

\begin{schemabox}{Stage 2: Pointwise-support schema}
{
  "type": "object",
  "additionalProperties": false,
  "required": ["claim_results"],
  "properties": {
    "claim_results": {
      "type": "array",
      "minItems": <N>,
      "maxItems": <N>,
      "items": {
        "type": "object",
        "additionalProperties": false,
        "required": [
          "claim_id",
          "supported"
        ],
        "properties": {
          "claim_id": {
            "type": "string",
            "enum": [
              "CL001",
              "CL002",
              "..."
            ]
          },
          "supported": {
            "type": "boolean"
          }
        }
      }
    }
  }
}
\end{schemabox}

\subsection{Validation and Retry Policy}
\label{app:validation-retry-policy}

\subsubsection{Claim Validation}

Claim responses were accepted only when they completed before the
8,192-token output ceiling, decoded as a JSON object containing at least one
claim, and passed the following protocol checks:

\begin{itemize}
    \item every claim was represented by a JSON object;
    \item claim text was non-empty and not duplicated within the response;
    \item evidence labels such as \texttt{[E001]} did not appear inside claim
          text;
    \item every claim cited at least one official evidence ID;
    \item evidence IDs were strings and were unique within each claim; and
    \item every cited evidence ID occurred in the allowed set supplied with
          the question.
\end{itemize}

After validation, claim identifiers were assigned canonically as
\texttt{CL001}, \texttt{CL002}, \ldots{} in output order. The original
model-generated identifier did not determine the final claim identifier.

The validator did not require every supplied official evidence item to be
cited. Official evidence could contain headings, bridge text, adjacent rows,
redundant context, or distractors. Uncited supplied evidence IDs were retained
in an audit field but did not invalidate an otherwise valid claim set.

These checks validate response structure and evidence provenance; they do not
independently establish semantic entailment between a claim and its cited
official evidence. We deliberately used no lexical-overlap, number-matching,
OCR-normalization, or arithmetic heuristics to accept or reject claims.
Semantic grounding, arithmetic, units, completeness, and atomicity were
governed by the frozen prompt and inspected through manual auditing.

\subsubsection{Claim Retries}

A failed initial claim response received at most three retries, producing a
maximum of four attempts. Every retry reused the complete original request
and appended the following instruction.

\begin{retryprompt}{Stage 1: Retry instruction}
Recreate the complete claim set from the original input and apply every system rule.
Ensure the claims jointly establish the reference answer, every claim is necessary and grounded, calculations and units are exact, and evidence_ids contain only supplied official evidence labels(*@\textemdash{}@*)not claim IDs. Return the complete corrected structure.
\end{retryprompt}

For every attempt, we retained the exact request body, raw response, proposed
claim objects, failure code, evidence IDs, token usage, finish reason, and
latency. Failed-attempt claims were never passed to the support-evaluation
stage.

Following audited retry exhaustion, two responses remained invalid solely
because they repeated byte-identical claim text. These duplicates were
losslessly consolidated: one copy of each distinct text was retained and its
evidence-ID list was replaced by the union of the duplicated copies. No claim
text was rewritten and no evidence ID was invented. This removed three
duplicate claim objects across two questions.

\subsubsection{Support Validation}

Support responses were accepted only when they:

\begin{itemize}
    \item completed before the 2,048-token output ceiling;
    \item decoded as a valid JSON object;
    \item returned a Boolean decision for every supplied claim ID;
    \item returned each supplied claim ID exactly once; and
    \item contained no unknown or duplicated claim IDs.
\end{itemize}

A failed support response received one retry, for a maximum of two attempts.
The retry reused the original request and appended the following instruction.

\begin{retryprompt}{Stage 2: Retry instruction}
Check the result again. Return exactly one decision for every supplied claim. Mark supported as true only when the single retrieved chunk entails the complete claim by itself.
\end{retryprompt}
No support request required a retry in the final production run. 

\subsection{Human Audit of Support Decisions}
\label{app:audit}

The Stage~2 judge marked 539{,}201 of 18{,}679{,}678 claim--fragment
decisions as supported (2.9\%). We audited a blinded sample of 100
judge-positive and 100 judge-negative decisions. On this balanced sample,
overall agreement was 84.0\% ($\kappa=0.68$): the annotator confirmed 68 of
100 positive decisions (95\% Wilson interval 58.3--76.3\%) and all 100
negative decisions (96.3--100.0\%). Reweighting the same cases to the
production frequencies of dataset, chunker, and judge label gives 68.6\%
agreement on positives, 100.0\% on negatives, and 99.1\% overall
($\kappa=0.81$); the intervals above describe the sampled cases, not the
reweighted rates. The judge therefore rarely misses support but grants it
too readily, so absolute claim recall is overstated. Because this bias is
present on both sides of every paired substitution, it affects effect
estimates only where the false-positive rate differs between the compared
conditions. Table~\ref{tab:audit} reports the breakdown by dataset.

\begin{table}[t]
\centering
\small
\setlength{\tabcolsep}{4pt}
\begin{tabular}{lrrrrr}
\toprule
Scope & Judge+ & $A_{+}$ & $A_{-}$ & Overall & $\kappa$ \\
\midrule
All            & 2.9 & 69 & 100 & 99.1 & 0.81 \\
FinanceBench   & 2.0 & 63 & 100 & 99.2 & 0.77 \\
LegalBench-RAG & 3.0 & 66 & 100 & 99.0 & 0.79 \\
MultiHop-RAG   & 3.2 & 71 & 100 & 99.1 & 0.82 \\
QMSum          & 1.5 & 55 & 100 & 99.3 & 0.70 \\
TAT-QA         & 2.1 & 85 & 100 & 99.7 & 0.91 \\
\bottomrule
\end{tabular}
\caption{Human audit of Stage~2 support decisions ($n=200$; 40 per
dataset). Judge+ is the production share of positive decisions (\%).
$A_{+}$ and $A_{-}$ are agreement on judge-positive and judge-negative
decisions, reweighted to production frequencies; Overall and $\kappa$ are
prevalence-weighted. Per-dataset rows rest on about 20 audited decisions per
label and are indicative only.}
\label{tab:audit}
\end{table}

\subsection{Inference Parameters}
\label{app:evaluation-inference-parameters}

Claim construction used a 22,000-token model context, an 8,192-token output
ceiling, tensor parallelism of two, and at most three retries after the
initial attempt. Pointwise support evaluation used a 16,384-token model
context, a 2,048-token output ceiling, and at most one retry. Both stages used
BF16 inference, FlashAttention~4, eager execution, strict guided JSON
decoding, disabled thinking, temperature $0$, top-$p=1$, and seed $42$.

\section{Model and Retrieval Configuration}
\label{app:model-configuration}

\paragraph{Neural retrieval.}
Table~\ref{tab:retriever-configuration} summarizes the six neural
retrievers. Prefixes are concatenated directly with the input. Dense
embeddings are L2-normalized and searched using exhaustive float32 cosine
similarity with TF32 disabled. Late-interaction models use L2-normalized
token embeddings and MaxSim.

\begin{table*}[t]
\centering
\caption{Neural retriever models and representations.}
\label{tab:retriever-configuration}
\footnotesize
\setlength{\tabcolsep}{6pt}
\renewcommand{\arraystretch}{1.12}
\begin{tabularx}{\textwidth}{@{}p{0.37\textwidth}X@{}}
\toprule
Model & Representation \\
\midrule
EmbeddingGemma-300M
& Native pooling; 768-dimensional L2-normalized embedding \\

Qwen3-Embedding-0.6B
& Last-token pooling; 1,024-dimensional L2-normalized embedding \\

GTE-ModernBERT
& CLS pooling; 768-dimensional L2-normalized embedding \\

LFM2.5-Embedding-350M
& CLS pooling; 1,024-dimensional L2-normalized embedding \\

GTE-ModernColBERT
& 128-dimensional L2-normalized token embeddings with MaxSim \\

LFM2.5-ColBERT-350M
& 128-dimensional L2-normalized token embeddings with MaxSim \\
\bottomrule
\end{tabularx}
\end{table*}

\paragraph{Semantic chunking.}
Semantic-512 uses
\texttt{jina-\allowbreak embeddings-\allowbreak v5-\allowbreak
text-\allowbreak nano-\allowbreak text-\allowbreak matching}.
Three-sentence windows are encoded with the
\texttt{\detokenize{Document: }} prefix, an 8,192-token model limit,
768-dimensional normalized embeddings, BF16, and FlashAttention~4.
Gradient-based boundaries use a sentence buffer of one. The resulting
source-exact chunks have zero overlap and are hard-capped at 512
\texttt{o200k\_base} tokens.

\paragraph{BM25 and fusion.}
BM25 uses BM25S with Lucene term weighting and IDF,
$k_1=1.2$, and $b=0.75$. Text is normalized with NFKC, Unicode
case-folded, and split into Unicode alphanumeric runs. We apply neither
stemming nor stop-word removal. Each hybrid condition combines the saved
BM25 and neural top-20 rankings using equal-weight reciprocal-rank fusion:
\[
s_{\mathrm{RRF}}(u)
=
\sum_{m\in\{\mathrm{BM25},\,\mathrm{neural}\}}
\frac{1}{60+\operatorname{rank}_{m}(u)}.
\]

\paragraph{Late-interaction retrieval.}
Both ColBERT models use FastPLAID with 4-bit residuals, four k-means
iterations, \texttt{seed=42}, \texttt{n\_ivf\_probe=8},
\texttt{n\_full\_scores=8192}, and no token pooling. Dense retrieval
performs an exhaustive corpus scan, whereas FastPLAID candidate generation
is approximate; we discuss this implementation asymmetry as a limitation.

\paragraph{Reranking}
We use the GTE, Qwen3, and Nemotron rerankers
(Table~\ref{tab:component-grid}). Each reranker scores only the raw question
and a retrieved chunk and preserves the first-stage top-20 candidate set.
GTE uses the tokenizer's question--document pair format with an
8,192-token limit. Nemotron uses
\texttt{\detokenize{question:{query} \n \n passage:{document}}} with an
8,192-token limit. Qwen uses its retrieval instruction and scores
$\operatorname{logit}(\mathrm{yes})-\operatorname{logit}(\mathrm{no})$
with a 32,768-token limit. Over-length inputs remove document tokens before
question tokens.

\section{Complete Per-Configuration and Per-Model Results}
\label{app:complete-results}

\begin{figure*}[p]
    \centering
    \includegraphics[
        width=0.98\textwidth,
        keepaspectratio
    ]{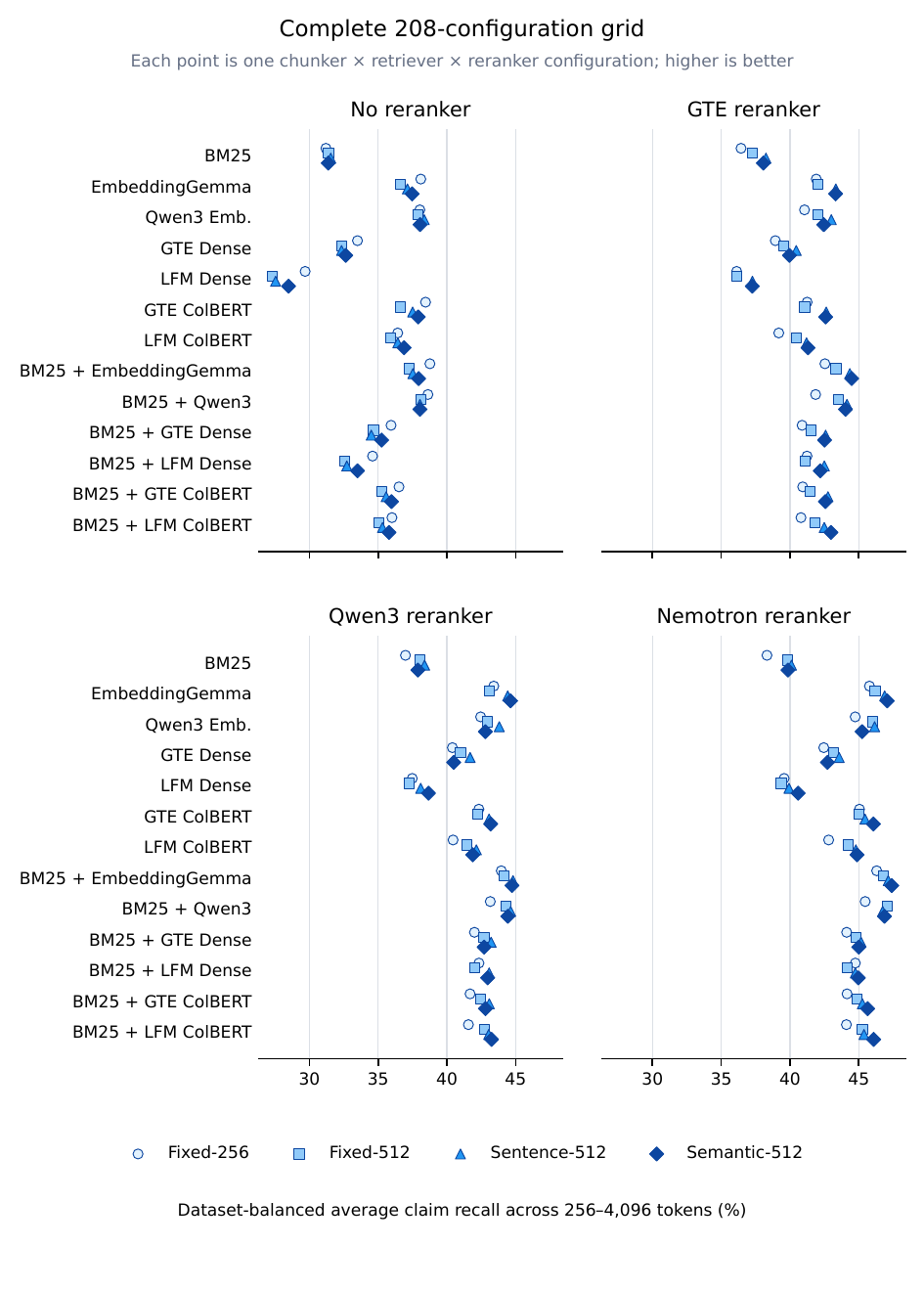}
    \caption{
    \textbf{Descriptive results for all 208 pipeline configurations.}
    Each point represents one chunker--retriever combination within the
    indicated reranking condition. Values are dataset-balanced average
    claim recall across the five context capacities. This figure describes
    complete-pipeline performance and is not interpreted as a paired
    component effect.
    }
    \label{fig:appendix-full-grid}
\end{figure*}

\begin{figure*}[p]
    \centering
    \includegraphics[
        width=0.98\textwidth,
        height=0.86\textheight,
        keepaspectratio
    ]{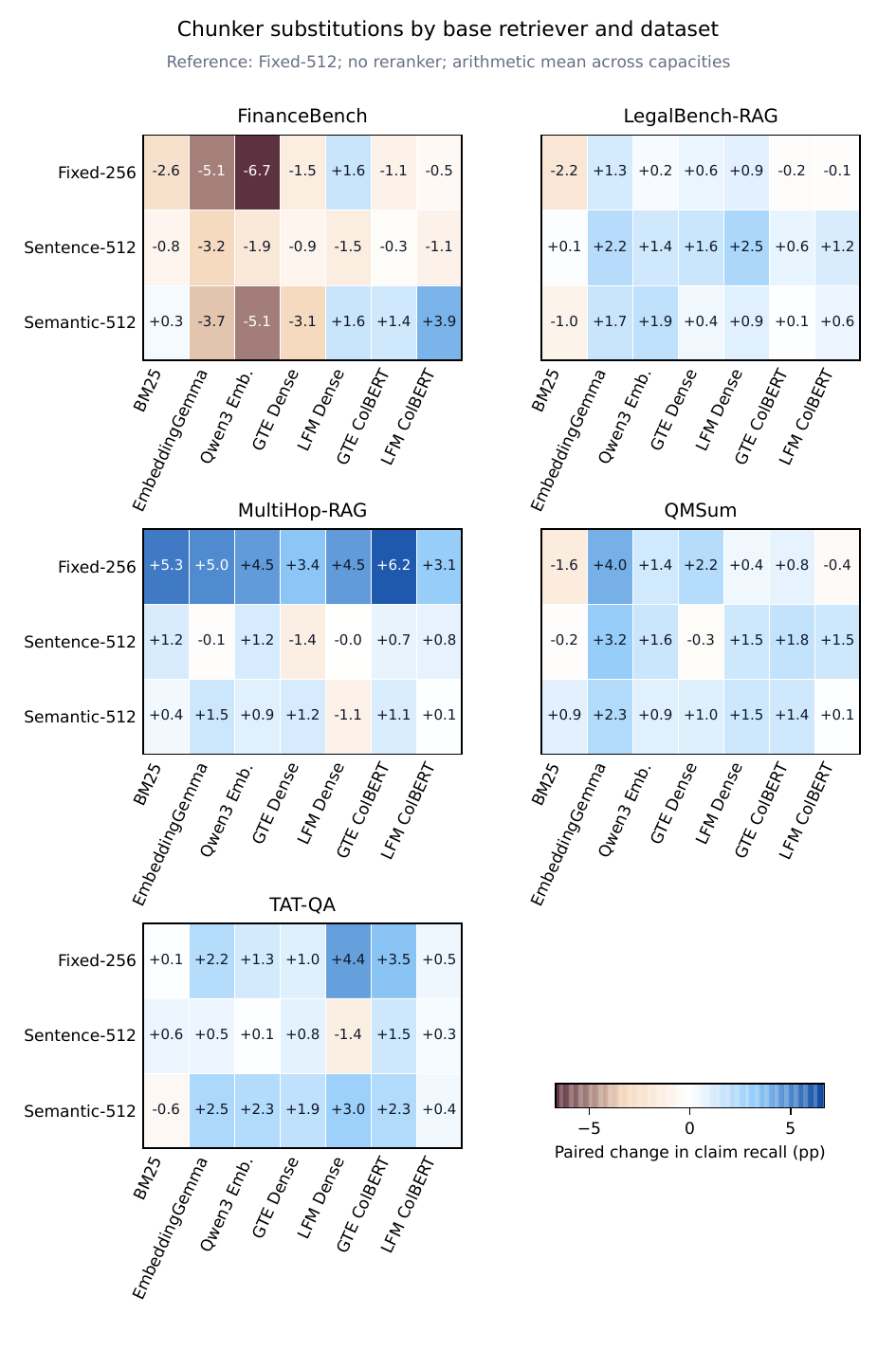}
    \caption{
    \textbf{Chunker effects for every dataset and base retriever.}
    Each cell reports the paired change in claim recall from replacing
    Fixed-512 with the indicated chunker, while holding the dataset,
    retriever, capacity, and no-reranker condition fixed. Values are
    percentage-point effects averaged equally across capacities.
    }
    \label{fig:appendix-chunker-models}
\end{figure*}

This appendix reports the complete model-level results underlying the
aggregated analyses in Section~\ref{sec:results}. All displayed values use
the arithmetic mean of question-level claim recall across the five context
capacities (256--4,096 tokens). Figure~\ref{fig:appendix-full-grid} is
descriptive; Figures~\ref{fig:appendix-chunker-models}--%
\ref{fig:appendix-reranker-nemotron} report paired component substitutions.

\begin{figure*}[p]
    \centering
    \includegraphics[
        height=0.82\textheight,
        width=0.92\textwidth,
        keepaspectratio
    ]{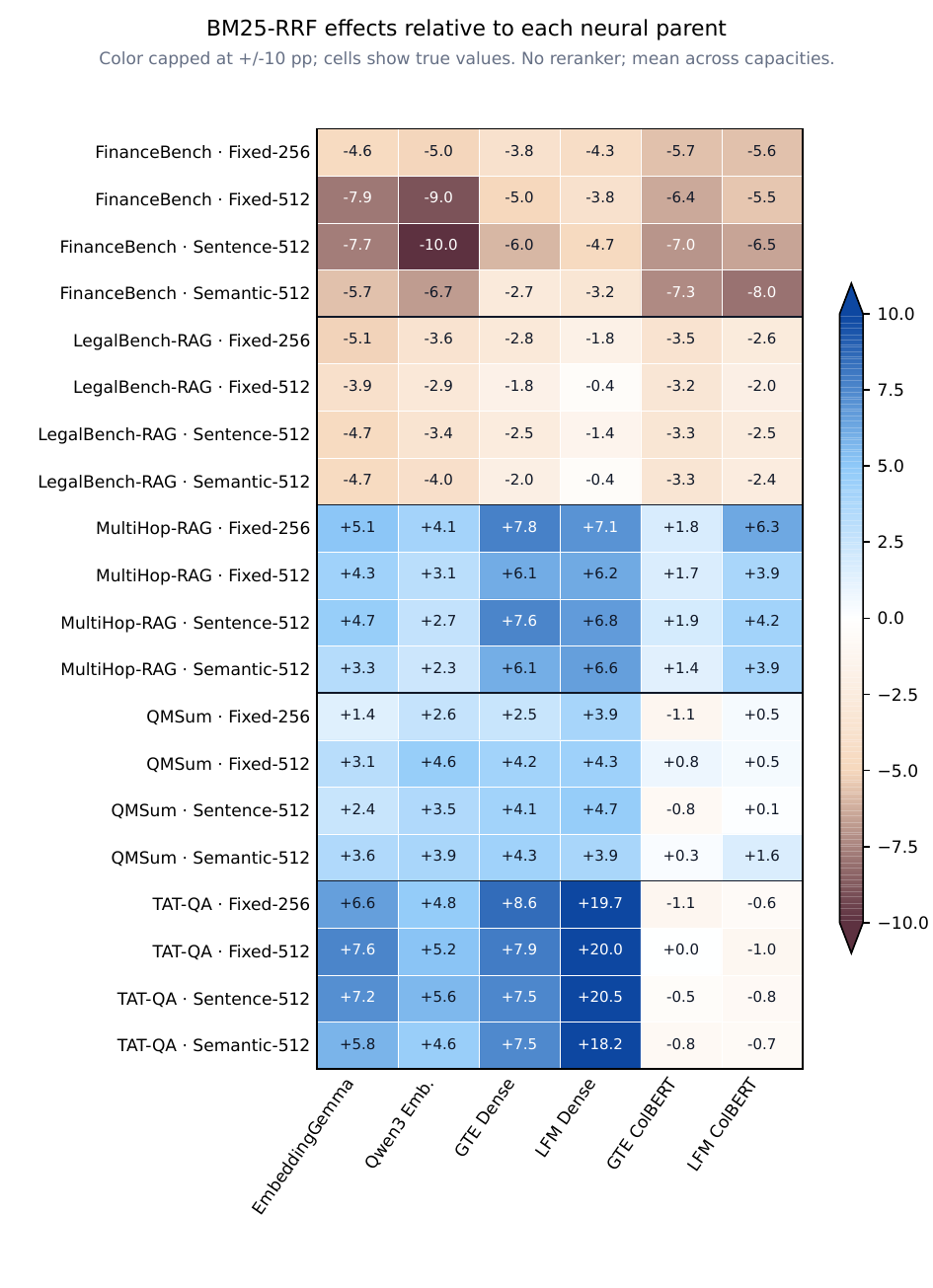}
    \caption{\textbf{All 120 matched BM25--RRF fusion effects.} Each cell compares
a BM25--RRF retriever with its exact neural parent under the same dataset,
chunker, capacity, and no-reranker condition. Values are paired
percentage-point changes in claim recall, averaged equally across capacities.
Colors are capped at $\pm$10 points so that smaller effects remain visible;
cells show the true values.}
    \label{fig:appendix-fusion-cells}
\end{figure*}

\begin{figure*}[p]
    \centering
    \includegraphics[width=\textwidth]{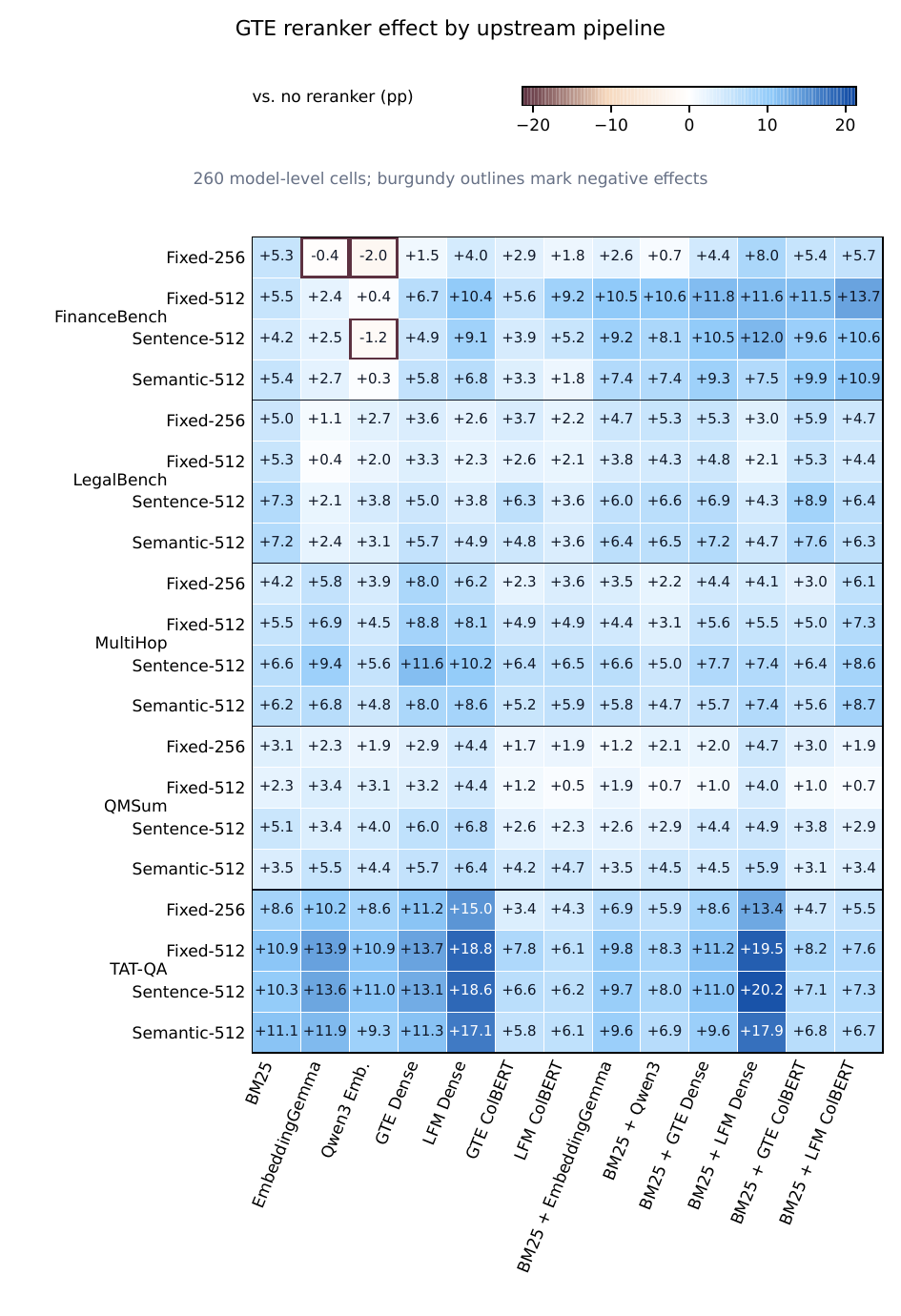}
    \caption{\textbf{GTE reranker effects across 260 upstream cells.}
    Each cell is the paired percentage-point change in claim recall relative
    to no reranker for the same dataset, chunker, and retriever, averaged
    equally across the five token capacities. Burgundy outlines mark
    negative effects.}
    \label{fig:appendix-reranker-gte}
\end{figure*}

\begin{figure*}[p]
    \centering
    \includegraphics[width=\textwidth]{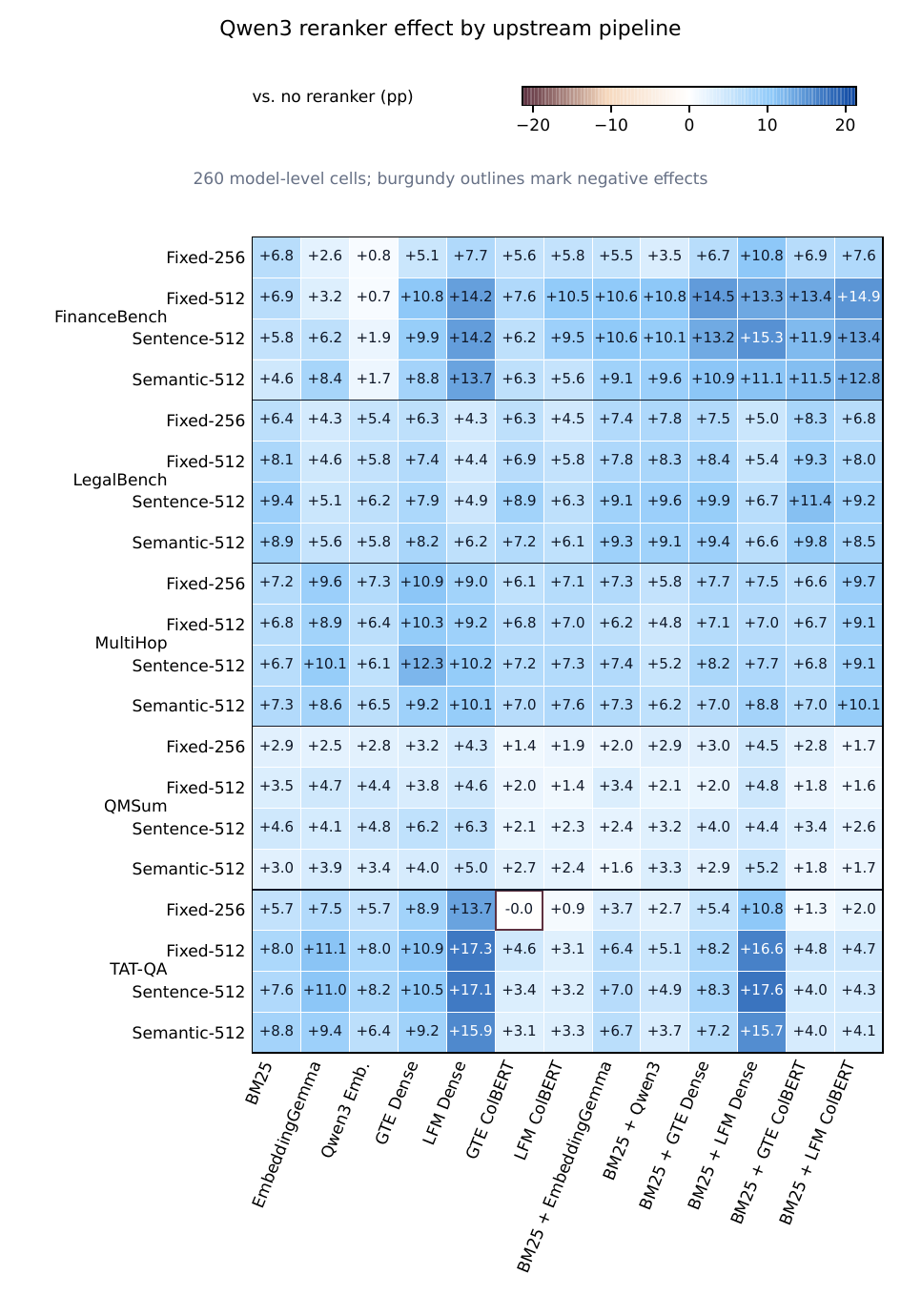}
    \caption{\textbf{Qwen3 reranker effects across 260 upstream cells.}
    Cells use the same paired comparison and capacity averaging as
    Figure~\ref{fig:appendix-reranker-gte}. Burgundy outlines mark
    negative effects.}
    \label{fig:appendix-reranker-qwen3}
\end{figure*}

\begin{figure*}[p]
    \centering
    \includegraphics[width=\textwidth]{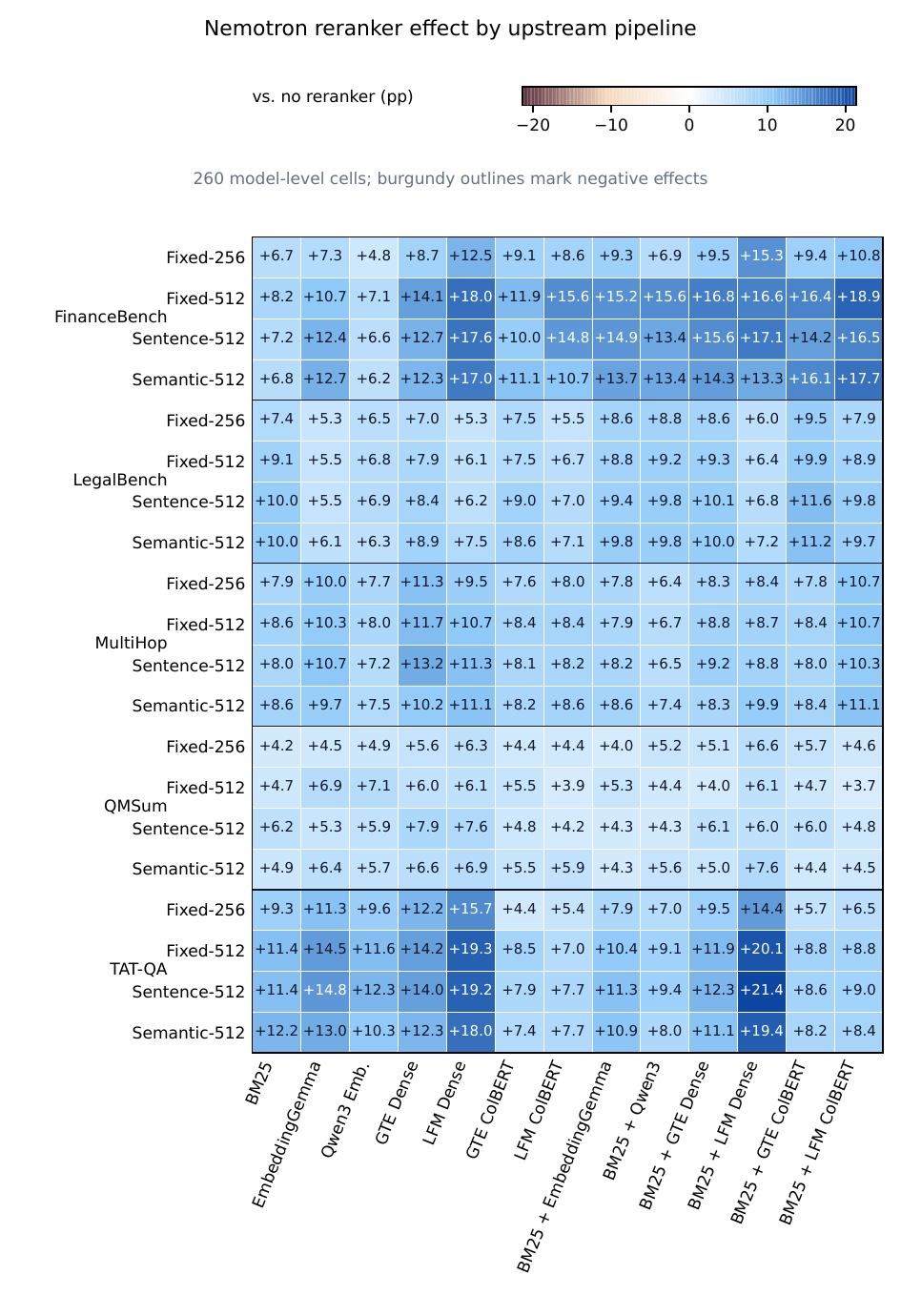}
    \caption{\textbf{Nemotron reranker effects across 260 upstream cells.}
    Cells use the same paired comparison and capacity averaging as
    Figure~\ref{fig:appendix-reranker-gte}. Across these three figures,
    776 of the 780 effects are positive; burgundy outlines identify
    the four negative cells.}
    \label{fig:appendix-reranker-nemotron}
\end{figure*}






\begin{table}[h]
\centering
\small
\resizebox{\columnwidth}{!}{%
\begin{tabular}{@{}llllr@{}}
\toprule
Reranker & Dataset & Chunker & Retriever & $\Delta$ (pp) \\
\midrule
GTE   & FinanceBench & Fixed-256    & EmbeddingGemma & $-0.40$ \\
GTE   & FinanceBench & Fixed-256    & Qwen3 Emb.     & $-2.00$ \\
GTE   & FinanceBench & Sentence-512 & Qwen3 Emb.     & $-1.20$ \\
Qwen3 & TAT-QA       & Fixed-256    & GTE ColBERT    & $-0.02$ \\
\bottomrule
\end{tabular}}
\caption{The four negative reranker effects among the 780 cells. $\Delta$ is
the paired change in claim recall relative to no reranker, averaged across
the five capacities.}
\label{tab:reranker-negative-cells}
\end{table}

\end{document}